\documentclass{SciPost}
\hypersetup{
    colorlinks,
    linkcolor={red!50!black},
    citecolor={blue!50!black},
    urlcolor={blue!80!black}
}

\DeclareSymbolFont{usualmathcal}{OMS}{cmsy}{m}{n}
\DeclareSymbolFontAlphabet{\mathcal}{usualmathcal}

\fancypagestyle{SPstyle}{
\fancyhf{}
\lhead{\colorbox{scipostblue}{\bf \color{white} ~SciPost Physics }}
\rhead{{\bf \color{scipostdeepblue} ~Submission }}

\fancyfoot[C]{\textbf{\thepage}}
}

\usepackage{epsfig,axodraw}
\usepackage{array,cite,amsmath,amssymb,multirow}
\usepackage[flushleft]{threeparttable}
\usepackage{subcaption}
\usepackage{subfiles}
\usepackage{kantlipsum}
\usepackage[usenames,dvipsnames]{xcolor}
\usepackage[breakable, theorems, skins]{tcolorbox}
\usepackage{float}
\usepackage{placeins}
\tcbset{enhanced}

\usepackage{lineno}
\usepackage{tikz}
\usepackage[compat=1.1.0]{tikz-feynman}
\tikzfeynmanset{warn luatex=false}
\usepackage{listings}
\usepackage{hhline}
\lstdefinestyle{mystyle}{
    basicstyle=\ttfamily\small,
    backgroundcolor=\color{white},
    frame=none,
    columns=fullflexible,
    keepspaces=true,
    showstringspaces=false,
    breaklines=true
}
\usepackage{pythonhighlight}

\newcommand{\newc}{\newcommand}
\newc{\diffd}{\mathrm{d}}
\newc{\gev}{\,GeV}
\newcolumntype{M}[1]{>{\centering\arraybackslash}m{#1}}
\newcolumntype{N}{@{}m{0pt}@{}}
\newc{\mev}{\,MeV}
\newc{\ra}{\rightarrow}
\newc{\rpv}{$\mathrm{\not\!R_p}$}
\newc{\rp}{$\mathrm{R_p}$}
\newc{\real}{\mathcal{R}e}
\newc{\alsm}{{\displaystyle \sum_{\alpha=1,2}}}
\newc{\besm}{{\displaystyle \sum_{\beta=1,2}}}
\newc{\al}{\alpha}
\newc{\sgn}{\mr{sgn}\,}
\newc{\be}{\beta}
\newc{\ga}{\gamma}
\newc{\de}{\delta}
\newc{\sla}{\!\!\!\!\!\not\:\:\!}
\newc{\slab}{\!\!\!\!\!\not\,\,\,}
\newc{\slac}{\!\!\!\!\!\!\!\not\,\,\,\,}
\newc{\met}{$\not\!\!E_T$}
\newc{\cw}{\cos\theta_W}
\newc{\sw}{\sin\theta_W}
\newc{\ssw}{\sin^2\theta_W}
\newc{\ccw}{\cos^2\theta_W}
\newc{\cbe}{\cos\beta}
\newc{\sbe}{\sin\beta}
\newc{\ort}{\frac1{\sqrt{2}}}
\newc{\sh}{\hat{s}}
\newc{\uh}{\hat{u}}
\newc{\tha}{\hat{t}}
\newc{\sa}{\sin\al}
\newc{\ca}{\cos\al}
\newc{\mz}{M_{\mr{Z}}}
\newc{\mw}{M_{\mr{W}}}
\newc{\bv}{$\mathrm{\not\!B}$}
\newc{\lv}{$\mathrm{\not\!L}$}
\newc{\ie}{{\it i.e.\/}\ }
\newc{\lam}{\lambda}
\newc{\cht}{\tilde{\chi}}
\newc{\glt}{\tilde{g}}
\newc{\upt}{\tilde{u}}
\newc{\qkt}{\tilde{q}}
\newc{\elt}{\tilde{\ell}}
\newc{\hgt}{\tilde{H}}
\newc{\nut}{\tilde{\nu}}
\newc{\dnt}{\tilde{d}}
\newc{\ftl}{\mr{\tilde{f}}}
\newc{\psb}{\bar{\psi}}
\newc{\rtt}{2^{1/2}}
\newc{\mut}{\tilde{\mu}}
\newc{\mr}{\mathrm}
\newc{\bath}{\bar{\theta}}
\newc{\tht}{\theta}
\newc{\JC}{{\bf J}}
\newc{\lra}{\longrightarrow}
\newc{\eg}{{\it e.g.\  }}
\newc{\me}{\mathcal{M}}
\newc{\dbm}{\partial_\mu}
\newc{\dbmu}{\stackrel{\leftrightarrow\  }{\partial^\mu}}
\newc{\sgm}{\sigma_\mu}
\newc{\captionB}[2]{\caption[{#1}]{{\small {#2}}}}
\newc{\ahref}[2]{#2}
\begin{document}

\pagestyle{SPstyle}

\noindent{\hfill \small MCnet-26-34}

\noindent{\hfill \small IPPP-26-74}

\noindent{\hfill \small SI-HEP-2026-34\\[0.1in]}

%%%%%%%%%%%%%%%%%%%%%%%%%%%%%%%%%%%%%%%%%%%%%%%%%%%%%%%%%%%%%%%%%%%%%%%%%%%%%%%%        
%%%% Title
%%%%%%%%%%%%%%%%%%%%%%%%%%%%%%%%%%%%%%%%%%%%%%%%%%%%%%%%%%%%%%%%%%%%%%%%%%%%%%%%
\begin{center}{\Large \textbf{\color{scipostdeepblue}{
        Automated Integration of BSM UFO Models into Herwig 7 through Matchbox and MadGraph\\
}}}\end{center}

%%%%%%%%%%%%%%%%%%%%%%%%%%%%%%%%%%%%%%%%%%%%%%%%%%%%%%%%%%%%%%%%%%%%%%%%%%%%%%%%        
%%%% Authors
%%%%%%%%%%%%%%%%%%%%%%%%%%%%%%%%%%%%%%%%%%%%%%%%%%%%%%%%%%%%%%%%%%%%%%%%%%%%%%%%
\begin{center}\textbf{
K.~Kandeel \textsuperscript{a,$\dagger$},
M.R.~Masouminia \textsuperscript{b},
S.~Pl\"atzer  \textsuperscript{c,$\star$}
}\end{center}

\begin{center}
  {\bf a} Department of Physics and Astronomy, University of Manchester, Manchester, U.K.
  \\
    {\bf b} Institute for Particle Physics Phenomenology, Durham University, Durham, U.K.
    \\
    {\bf c} Theoretische Physik 1, Center for Particle Physics Siegen, and Cluster of Excellence “Color meets Flavor,”
Universit\"at Siegen, 57068 Siegen, Germany
    \\[\baselineskip]
    $\dagger$ \href{mailto:karim.kandeel@manchester.ac.uk}{\small karim.kandeel@manchester.ac.uk}
$\star$ \href{mailto:simon.plaetzer@uni-siegen.de}{\small simon.plaetzer@uni-siegen.de}
\end{center}

%%%%%%%%%%%%%%%%%%%%%%%%%%%%%%%%%%%%%%%%%%%%%%%%%%%%%%%%%%%%%%%%%%%%%%%%%%%%%%%%        
%%%% Abstract
%%%%%%%%%%%%%%%%%%%%%%%%%%%%%%%%%%%%%%%%%%%%%%%%%%%%%%%%%%%%%%%%%%%%%%%%%%%%%%%%
\section*{\color{scipostdeepblue}{Abstract}}
\textbf{\boldmath{%
    %%%%%%%%%% TODO: ABSTRACT
    We present an extension of the Universal \textsf{FeynRules} Output (UFO) interface in \textsf{Herwig~7} that integrates \textsf{MadGraph} matrix elements (MEs) for physics beyond the Standard Model into the \texttt{Matchbox} framework. Building on the existing UFO model-conversion infrastructure, the new implementation makes the model's particles and interactions available to \texttt{Matchbox} for process construction, while using \textsc{MadGraph} to generate the corresponding hard-scattering amplitudes. We extend the amplitude interface to retain contributions separated by coupling order and to select their combinations at both the matrix-element and squared-matrix-element levels. This provides control over the perturbative content of calculations involving additional interactions and effective-field-theory operators. We also address the transfer of Standard Model (SM) parameters such as electroweak and strong-coupling inputs from the UFO model to \textsf{Herwig} and automate the generation of model-specific steering files. The resulting workflow connects UFO model definitions and externally generated MEs to \texttt{Matchbox} phase-space integration and leading-order event generation with parton showering and hadronisation, while preserving the existing UFO-based hard-process generation route in \textsf{Herwig~7}.
%%%%%%%%%% END TODO: ABSTRACT
}}

\vspace{\baselineskip}

\vspace{10pt}
\noindent\rule{\textwidth}{1pt}
\tableofcontents
\noindent\rule{\textwidth}{1pt}
\vspace{10pt}

%\maketitle
%\flushbottom

\section{Introduction}
\label{sec:introduction}

% Why the use of UFO models is increasingly important for today's event generators, what they are and how they are generated
The use of Universal \textsf{FeynRules} Output (UFO) models has become increasingly important for contemporary event generators because the rapidly expanding range of beyond the Standard Model (BSM) theories and effective field theories makes the manual implementation, validation and maintenance of model-specific particle content and Feynman rules impractical. A UFO model is a generator-independent, Python-based representation of a quantum field theory in which the information required for perturbative calculations is organised into interconnected modules defining the particle spectrum, external and internal parameters, couplings, interaction vertices, Lorentz tensors, colour structures and coupling-order hierarchies~\cite{Degrande:2011ua,Darme:2023jdn}. Depending on its intended perturbative accuracy, a UFO model may additionally contain decay information, ultraviolet counterterms and rational $R_2$ terms for automated one-loop calculations~\cite{Degrande:2014vpa,Darme:2023jdn}.

UFO libraries are normally generated from a Lagrangian-level implementation in symbolic packages such as \textsf{FeynRules}~\cite{Christensen:2008py,Alloul:2013bka} or \textsf{SARAH}~\cite{Staub:2008uz,Staub:2013tta}. The symbolic program derives the corresponding Feynman rules, decomposes each interaction into a basis of colour and Lorentz structures, assigns the resulting coefficients to the appropriate coupling orders, and exports this information as an executable Python package. Separating the model definition from the numerical matrix-element (ME) evaluation allows the same implementation to be interpreted by independent computational tools, reducing duplicated model-development effort and providing a common description of the theory. Within a general-purpose event generator, the imported particle properties, parameters and couplings must then be mapped onto its internal model representation, while the interaction structures must be connected consistently to subprocess construction, phase-space integration, parton showering and particle decays.

% How do we deal with UFO integration in Herwig 7? Brief intro on the ufo2herwig machinery, its purpose, capabilities and limitations
UFO models are incorporated into \textsf{Herwig~7} through the \texttt{ufo2herwig} conversion framework, originally introduced as part of the BSM module of \textsf{Herwig++}~\cite{Bahr:2008pv, Bellm:2013hwb, Bellm:2015jjp} and subsequently maintained within \textsf{Herwig~7}~\cite{Bellm:2015jjp, Bellm:2019zci, Bewick:2023tfi, Bellm:2025pcw}. Rather than interpreting the UFO Python modules during event generation, \texttt{ufo2herwig} imports the model at conversion time and translates its particle, parameter, coupling and vertex definitions into model-specific C++ classes compatible with the repository and helicity-amplitude infrastructure of \textsf{Herwig}. The converter constructs the particle-data definitions, evaluates the external and derived model parameters, generates the corresponding coupling expressions and vertex classes, and writes the model, build and steering files required to compile and load the generated implementation.

The standard input file generated by \texttt{ufo2herwig} for simulating the hard process employs the \texttt{TwoToTwoProcessConstructor}, conventionally instantiated as \texttt{HPConstructor}, to construct tree-level $2\to2$ subprocesses from the imported vertices, while the associated decay constructors derive the available decay modes from the same model information. The applicability of this approach is constrained by the structures that can be translated into the native \textsf{Herwig} representation. Only supported combinations of particle spins, Lorentz tensors and colour structures can be converted. On top of that, vertices of multiplicity five or greater are excluded and vertices outside the implemented analytic or generic-vertex bases are omitted with diagnostic warnings. The standard hard-process construction is additionally restricted to the $2\to2$ topologies and colour configurations supported by the internal \texttt{GeneralHardME} implementation. Successful conversion of a UFO library therefore does not provide the process multiplicity or structural generality of an automated external ME generator.

% Why do we need this development (automated integration of BSM UFO models into Matchbox through the ufo2herwig construct)?
The need for an automated connection between UFO models and Matchbox is particularly evident in view of recent developments in the angular-ordered (AO) parton shower in \textsf{Herwig~7}. The original QCD and QED evolution has been extended to include helicity-dependent electroweak (EW) radiation, providing quasi-collinear splitting kernels for the emission and branching of massive gauge and Higgs bosons~\cite{Masouminia:2021kne}, together with a subsequent gauge-invariant treatment of longitudinal vector-boson modes~\cite{Masouminia:2026udz}. More generally, the AO shower has been extended to BSM radiation through a process- and model-independent construction in which particles, couplings and interaction vertices generated by \texttt{ufo2herwig} are used to construct helicity-dependent splitting functions for supported combinations of scalar, fermion and vector fields~\cite{Lee:2023hef}. These developments allow the shower evolution to depend directly on the interaction structure of an imported UFO model, but do not address the generation of the hard process from which that evolution is initiated.

Before the development presented here, two routes were available for simulating events with a custom UFO model and showering them with \textsf{Herwig}. In the first, the model is converted with \texttt{ufo2herwig} and the hard process is simulated by \textsf{Herwig} itself. Process constructors, like \texttt{HPConstructor}, are then called to build the tree-level MEs directly from the converted vertices, and the resulting events are showered, decayed and hadronised within the same run. In the second, the hard process is generated by an external event generator, such as \textsc{MadGraph5\_aMC@NLO}~\cite{Alwall:2014hca, Bellm:2015jjp} (hereafter, \textsf{MadGraph}), which reads the same UFO model and writes the events to a Les Houches event (LHE) file~\cite{Boos:2001cv,Alwall:2006yp}. \textsf{Herwig} then reads this file and performs the shower, decays and hadronisation, although any new particles appearing in the events must still be defined in \textsf{Herwig}, typically through the same \texttt{ufo2herwig} conversion. The present development adds a third route, in which \texttt{Matchbox} constructs the subprocesses of the converted model, performs the phase-space integration and generates the events, while \textsf{MadGraph} acts as an external provider of the tree-level amplitudes. As in the first route, the events are then showered, decayed and hadronised within the same \textsf{Herwig} run, but without the restrictions of the internal process construction discussed below.

The new route differs from the LHE-based approach mainly in the spin and colour information available to the subsequent evolution. An LHE record provides, for each event, the momenta of the external particles, at most a helicity label for each of them and a single colour flow in the leading-colour approximation~\cite{Boos:2001cv,Alwall:2006yp}. The spin-density matrix of the hard process cannot be reconstructed from this information, so unstable particles decayed by \textsf{Herwig}, such as top quarks or heavy BSM states, lose their spin correlations with the rest of the event. These correlations can be retained only by performing the decays in the external generator, either within the ME or with dedicated tools like \textsc{MadSpin}~\cite{Artoisenet:2012st} that usually come at an accuracy cost. In the \texttt{Matchbox} route, by contrast, the helicity- and colour-resolved amplitudes are evaluated within \textsf{Herwig} at each phase-space point. The spin-density matrix of the hard process is therefore available to the decays and to the spin-correlation algorithm of the angular-ordered shower~\cite{Richardson:2001df,Richardson:2018pvo}, so that both reflect the polarisation of the hard process. Likewise, the colour structure is not reduced to a single colour flow at the interface. The colour flow that initiates the shower is assigned by \textsf{Herwig} from the colour-decomposed amplitudes, and colour-correlated MEs remain accessible, as required for colour-improved shower evolution~\cite{Platzer:2012np,Platzer:2018pmd} and for a future extension to next-to-leading-order (NLO) matching. The effect of the spin correlations is illustrated for top-quark pair production in Section~\ref{sec:validation}. Moreover, the pre-existing workflows were particularly restrictive for effective theories in which amplitudes with identical external states contain contributions distinguished by their coupling orders, often requiring explicit control over the corresponding squared contributions and interference terms. The pre-existing \texttt{Matchbox}-\textsf{MadGraph} interface did not support the selection of individual squared-ME contributions, including interference terms, through model-specific coupling-order restrictions.

% Summary of this work.
In this work, we extend the \texttt{Matchbox}-\textsf{MadGraph} interface and the \texttt{ufo2herwig} conversion script so that BSM UFO models can be used directly for leading-order (LO) hard-process generation within \textsf{Herwig~7}. The converted particles are registered as Matchbox particle groups, and the corresponding interaction vertices are supplied to the Feynman diagram generator framework, allowing the process factory module to construct candidate partonic subprocesses from the imported model. The conversion procedure also generates a dedicated, model-specific Matchbox steering file containing the absolute path of the external UFO directory, the \textsf{MadGraph} amplitude-provider configuration, an editable process definition and, where available, a model-specific SM parameters configuration. For each accepted subprocess, the existing Matchbox framework communicates the required subprocesses to \textsf{MadGraph}, generates the corresponding helicity and colour amplitudes, constructs the Fortran interface, and compiles the amplitude library. We further introduce a general interface for model-specific coupling-order constraints and extend the amplitude representation to retain the individual split-order components returned by \textsf{MadGraph}. The desired contributions to the total squared-ME are assembled together according to the selected coupling-order combination, including ME-level or squared-ME-level restrictions such as $\texttt{NP}$ or $\texttt{NP}^2$. The present implementation is restricted to tree-level LO MEs supplied by \textsf{MadGraph} and their combination with the standard LO shower configuration. General NLO UFO amplitudes, NLO subtraction or NLO+PS matching are outside the scope of this work.

% Paper outline.
The remainder of this paper is organised as follows. Section~\ref{sec:matchbox} reviews the existing Matchbox-\textsf{MadGraph} interface, including subprocess discovery, communication with the external amplitude generator, construction of the compiled amplitude library and propagation of model parameters. Section~\ref{sec:implementation} describes the automated UFO integration, covering model registration, generated steering, external-model path handling, parameter-card construction and the treatment of electroweak and strong-coupling inputs. Section~\ref{sec:split-orders} presents the coupling-order interface and the decomposition and recombination of split-order amplitudes at the squared-ME level. Section~\ref{sec:validation} validates the implementation for representative LO processes and coupling-order selections, and examines spin correlations in top-quark decays. Section~\ref{sec:examples} provides the user-facing workflow and the information required to reproduce the calculations. Section~\ref{sec:conclusions} presents the conclusions and directions for further development.

% no text style needed for section titles 
\section{The Matchbox-MadGraph Interface}
\label{sec:matchbox}

% What does Matchbox do?
\texttt{Matchbox} is the process-construction, phase-space integration and perturbative event-generation framework of \textsf{Herwig~7}~\cite{Platzer:2011bc,Bellm:2013hwb,Bellm:2015jjp,Reuschle:2016ndi,Bellm:2017bvx,Bellm:2019zci,Bewick:2023tfi,Bellm:2025pcw}. A calculation is configured through a process factory that expands the requested incoming and outgoing particle groups and enumerates the subprocesses satisfying the imposed charge, colour, lepton-number, quark-number, flavour and requested coupling order restrictions~\cite{Reuschle:2016ndi,Bellm:2025pcw}. Each surviving subprocess is offered to the external amplitude provider, which supplies helicity-resolved colour flow amplitudes through the common \texttt{MatchboxAmplitude} interface. Contributing tree topologies are reconstructed from the registered interaction vertices at the requested coupling orders and used to construct process-dependent phase-space mappings and hard-process histories. The resulting channels are combined through adaptive multi-channel integration before event unweighting and generation~\cite{Platzer:2011dr,Platzer:2013esa,Reuschle:2016ndi,Bellm:2025pcw}.

At NLO, the framework assembles the Born, real-emission, virtual and Catani-Seymour subtraction contributions and provides their matching to the parton shower~\cite{Catani:1996vz,Catani:2002hc,Platzer:2011bc,Reuschle:2016ndi,Rauch:2016upa,Cormier:2018tog}. The same organisation supplies the fixed-order input required for LO and NLO multi-jet merging~\cite{Platzer:2012bs,Bellm:2017ktr}. The present application uses only the infrastructure for the Born calculations. Throughout the calculation, \texttt{Matchbox} retains the colour and helicity information required for colour-basis contractions, colour-correlated MEs, hard-process colour-flow assignment and the spin-density matrices propagated to the subsequent shower and decay algorithms~\cite{Platzer:2012np,Platzer:2013fha,Sjodahl:2014opa,Platzer:2018pmd,Richardson:2001df,Richardson:2018pvo,Bellm:2025pcw}.

% What does the Matchbox-MadGraph interface do?
The interface realises \textsf{MadGraph} as an external amplitude provider for \texttt{Matchbox}~\cite{Alwall:2011uj,Alwall:2014hca,Bellm:2013hwb,Bellm:2015jjp,Reuschle:2016ndi}. Within \textsf{Herwig}, this functionality is implemented by \texttt{MadGraphAmplitude}, a concrete \texttt{MatchboxAmplitude} class registered with the process factory. For each candidate partonic subprocess, this invokes the diagram generator at the requested QCD and electroweak coupling orders. Subprocesses with no compatible tree topology are rejected, while accepted subprocesses are recorded for external amplitude generation. \texttt{Matchbox} consequently retains responsibility for subprocess enumeration, phase-space integration and event generation, while \textsf{MadGraph} supplies the numerical hard-scattering amplitudes. Although the interface can also request virtual contributions, the present application uses only its tree-level Born amplitudes.

% How are the subprocesses communicated to MadGraph?
For each accepted subprocess, \texttt{MadGraphAmplitude} serialises the external state as an ordered sequence of Particle Data Group identifiers, with the first two entries interpreted as incoming particles. Tree-level subprocesses are written to \texttt{BornAmplitudes.dat}, while subprocesses requiring virtual QCD corrections are written to \texttt{VirtAmplitudes.dat}. These files define the complete set of requested amplitudes and also provide manifests against which an existing process library can be checked. During external-amplitude initialisation, \texttt{mg2herwig} reads both lists and constructs the \textsf{MadGraph} command file \texttt{proc.dat}. The first subprocess is introduced using \texttt{generate}, subsequent subprocesses through \texttt{add process}, and each is assigned a numerical identifier used by the compiled interface. The QCD and electroweak coupling-order bounds supplied by \texttt{Matchbox} are translated into the corresponding \texttt{QCD<=} and \texttt{QED<=} restrictions, while entries from \texttt{VirtAmplitudes.dat} additionally receive the \texttt{[ virt=QCD ]} specification. The final command, \texttt{output matchbox}, instructs \textsf{MadGraph} to generate the process library in a special format required by \textsf{Herwig}~\cite{Alwall:2014hca,Reuschle:2016ndi,Bellm:2025pcw}.

% How is the external amplitude library produced and used?
\textsf{MadGraph} executes \texttt{proc.dat} and generates process-specific Fortran routines that compute amplitudes on a per-helicity-per-colour-flow basis and colour structures for the requested subprocesses. The \texttt{mg2herwig} script then constructs \texttt{InterfaceMadGraph.f} from a template by inserting \texttt{SELECT CASE} dispatch blocks that map each numerical process identifier onto the corresponding generated Born or virtual routine. The interface additionally exposes the colour-decomposed amplitudes, their leading-colour limits, the number and ordering of colour structures, and the vector-polarisation routines required by \texttt{MadGraphAmplitude}. \texttt{mg2herwig} collects the generated Fortran sources and model dependencies, writes the associated makefile, and compiles them together with this dispatch layer into the dynamically loadable library \texttt{InterfaceMadGraph.so}~\cite{Reuschle:2016ndi,Bellm:2025pcw}. During \textsf{Herwig} initialisation, \texttt{MadGraphAmplitude} loads this library and associates each \texttt{Matchbox} subprocess with its numerical identifier.

At runtime, \textsf{MadGraph} acts purely as a provider of colour-decomposed helicity amplitudes, while all colour algebra is performed within \texttt{Matchbox}. Consider a subprocess with $n$ external legs, momenta $p=\{p_1,\dots,p_n\}$ and helicities $\lambda=\{\lambda_1,\dots,\lambda_n\}$. At each phase-space point and for each helicity configuration $\lambda$, \texttt{MadGraphAmplitude} calls the generated Born routine with the physical momenta. A single call evaluates all Feynman diagrams of the subprocess and returns the complete set of partial amplitudes, $\mathcal{J}_{\alpha,\lambda}(p)$, the coefficients of the colour decomposition,
\begin{equation}
  \label{eq:mg-colour-decomposition}
  \mathcal{M}_\lambda(p) \;=\; \sum_{\alpha=1}^{N_{\rm col}}
  \mathcal{J}_{\alpha,\lambda}(p)\,\mathcal{C}_\alpha \,,
\end{equation}
where the colour structures $\mathcal{C}_\alpha$ are products of open quark lines $(t^{a_1}\cdots t^{a_m})_{ij}$ and closed traces $\mathrm{Tr}(t^{b_1}\cdots t^{b_l})$ of fundamental $\mathrm{SU}(N_c=3)$ generators. Since these are elements of the trace basis $\{|c_k\rangle\}_{k=1}^{d}$ that \texttt{Matchbox} constructs with \textsf{ColorFull}~\cite{Sjodahl:2014opa}, each partial amplitude is mapped to a colour flow amplitude, $\mathcal{A}_{k,\lambda}(p)$, and assigned directly to the corresponding basis vector, giving the colour-space vector,
\begin{equation}
  \label{eq:mb-colour-vector}
  |\mathcal{M}_\lambda(p)\rangle \;=\; \sum_{k=1}^{d}
  \mathcal{A}_{k,\lambda}(p)\,|c_k\rangle \,.
\end{equation}
All $N_{\rm col}$ partial amplitudes returned for a given $\lambda$ are cached in the associated class \texttt{MatchboxXComb}, so that \textsf{MadGraph} is called exactly once per helicity configuration and phase-space point, and helicity configurations whose amplitudes vanish over an initial set of phase-space points are subsequently skipped for computational efficiency.

The spin- and colour-averaged squared matrix element is then obtained by contracting the cached amplitude vectors with the colour matrix $S_{kl}\equiv\langle c_k|c_l\rangle$,
\begin{equation}
  \label{eq:me2}
  \overline{|\mathcal{M}|^2} \;=\; \frac{\mathcal{S}}{n_a\,n_b}
  \sum_{\lambda} \langle\mathcal{M}_\lambda|\mathcal{M}_\lambda\rangle
  \;=\; \frac{\mathcal{S}}{n_a\,n_b}
  \sum_{\lambda} \sum_{k,l=1}^{d}
  \mathcal{A}^{*}_{k,\lambda}\, S_{kl}\, \mathcal{A}_{l,\lambda} \,,
\end{equation}
where $n_{a,b}$ count the spin and colour degrees of freedom of the incoming partons and $\mathcal{S}$ is the final-state symmetry factor. The colour matrix is computed by \texttt{Matchbox} itself via \textsf{ColorFull} and evaluated numerically once per set of external colour representations and reused by all subprocesses that share it. Because \texttt{Matchbox} has access to the amplitudes rather than only to their square, the colour-correlated matrix elements required for Catani--Seymour dipole subtraction~\cite{Catani:1996vz} follow from the same cached amplitudes,
\begin{equation}
  \label{eq:colour-correlated}
  \sum_{\lambda} \langle\mathcal{M}_\lambda|\,
  \mathbf{T}_i\cdot\mathbf{T}_j\,|\mathcal{M}_\lambda\rangle
  \;=\; \sum_{\lambda} \sum_{k,l=1}^{d}
  \mathcal{A}^{*}_{k,\lambda}\,
  \langle c_k|\,\mathbf{T}_i\cdot\mathbf{T}_j\,|c_l\rangle\,
  \mathcal{A}_{l,\lambda} \,,
\end{equation}
with the colour-insertion matrices $\langle c_k|\mathbf{T}_i\cdot\mathbf{T}_j|c_l\rangle$ likewise computed by \texttt{Matchbox}.

% How are model parameters supplied to the generated amplitudes?
The generated \textsf{MadGraph} routines obtain their numerical model parameters from a Les Houches parameter card loaded during amplitude initialisation. For the pre-existing \texttt{loop\_sm} and \texttt{heft} UFO configurations, \texttt{MadGraphAmplitude} writes \texttt{MG-Parameter.dat} in the run directory, containing the masses and widths required by the interface together with the \textsf{Herwig} values of $\alpha_{\mathrm{s}}$, $\alpha_{\mathrm{EM}}(M_Z)$, $G_{\mathrm{F}}$ and $\sin^2\theta_{\mathrm{W}}$. The \texttt{mg2herwig} script inserts these values into the appropriate parameter-card template and writes the resulting \texttt{param\_card.dat} or \texttt{param\_card\_heft.dat} alongside the run-time amplitude data~\cite{Reuschle:2016ndi,Bellm:2025pcw}. When \texttt{InterfaceMadGraph.so} is first loaded, its \texttt{MGInitProc} entry point passes the card to the \textsf{MadGraph} \texttt{setpara} routine, thereby initialising the masses, widths and couplings used by every generated subprocess. The extension of this mechanism to arbitrary UFO parameters, and the steering commands through which those parameters are modified, are described in Section~\ref{sec:implementation}.

% What was missing before this work?
Before the present development, \texttt{ufo2herwig} and the \texttt{Matchbox}-\textsf{MadGraph} interface provided complementary but disconnected capabilities. The former translated a UFO library into \textsf{Herwig} particle, parameter, coupling and vertex classes, whereas the latter generated external amplitudes for models already accessible to \textsf{MadGraph}~\cite{Bellm:2013hwb,Bellm:2015jjp,Reuschle:2016ndi}. No complete workflow associated the same external UFO definition with both systems: \texttt{ufo2herwig} did not generate Matchbox-specific steering, register the imported particle groups and interaction vertices with the Matchbox diagram generator, or pass the UFO location automatically to \texttt{MadGraphAmplitude}. Although the \textsf{MadGraph} interface could be pointed towards an external model directory, parameter-card generation relied on model-dependent script execution or manual preparation and did not robustly support the package-relative imports used by contemporary UFO libraries.

The interface also translated only the standard QCD and electroweak coupling orders into \textsf{MadGraph} process restrictions. Additional model-specific orders, such as \texttt{NP}, were not propagated consistently, while squared split-order selections such as $\texttt{NP}^2$ required generated routines and calling conventions not provided by the existing Matchbox export path.

\section{Automated UFO Integration}
\label{sec:implementation}

% User-facing goal.
The user-facing objective of this development is to automate the procedure for using an external UFO model within \texttt{Matchbox} with user-input limited to model conversion and steering-level configuration. Given a UFO model directory, \texttt{ufo2herwig} generates the native \textsf{Herwig} model implementation together with a dedicated \texttt{Matchbox} input file. Collectively, these load the converted model, record the external UFO location, configure \texttt{MadGraphAmplitude} and provide the particle and vertex information required for subprocess construction. After compiling the generated model, the user needs only to select the physical process in the generated input file and, where necessary, adjust the model parameters and coupling-order restrictions. Reading this input with \textsf{Herwig} causes \texttt{Matchbox} to enumerate the contributing partonic subprocesses and \textsf{MadGraph} to generate, compile and load the corresponding amplitude library. All model-dependent choices are therefore exposed through the generated steering files, without requiring manual modification of \texttt{proc.dat}, the generated Fortran routines or the \textsf{MadGraph} interface source, while the existing \texttt{HPConstructor}-based workflow remains available independently for use in \textsf{Herwig} outside of \texttt{Matchbox}.

% What does ufo2herwig already translate?
Before the extensions introduced here, \texttt{ufo2herwig} already translated the static content of a UFO library into an executable \textsf{Herwig} model~\cite{Bellm:2013hwb,Bellm:2015jjp}. Each physical UFO particle is represented by a \texttt{ThePEG::ParticleData} object carrying its Particle Data Group identifier, spin, colour representation, electric charge, mass, width and particle-antiparticle relation, and is placed in a model-specific repository directory. External UFO parameters are stored as members of a generated class derived from \texttt{BSMModel} and exposed through repository interfaces where appropriate, while masses and widths are obtained from the corresponding particle data. Expressions defining internal parameters are translated from Python into \texttt{C++}, evaluated during model initialisation and propagated back to any dependent particle masses and widths. UFO coupling expressions are similarly converted into \texttt{C++} expressions referring to the generated parameter accessors. For each supported interaction, the converter analyses the participating spins, Lorentz tensors, colour structures and coupling-order assignments, maps them onto the corresponding native or generic \textsf{Herwig} helicity-vertex basis and generates one or more concrete vertex classes containing the particle ordering, colour structure and numerical \texttt{setCoupling} implementation. The model class and generated vertices are compiled into a dynamically loadable library, while the accompanying repository file creates the particle and model objects, loads the vertex instances and associates them with the model. The present development therefore does not replace the existing UFO translation, but makes the resulting particle and interaction representation available to the \texttt{Matchbox} process-construction algorithms and connects it consistently to external \textsf{MadGraph} amplitudes.

% How is the UFO model passed to MadGraph and how are BSM particles made available to Matchbox?
To connect the converted model to external amplitude generation, \texttt{ufo2herwig} resolves the supplied UFO directory to an absolute path and writes it to the generated \texttt{Matchbox} input as the \texttt{Model} setting of \texttt{MadGraphAmplitude}. During initialisation, this path is passed to \texttt{mg2herwig} and written as the \texttt{import model} command in \texttt{proc.dat}, ensuring that \textsf{MadGraph} imports the same UFO model. In parallel, \texttt{ufo2herwig} creates a \texttt{Matchbox} particle group for each imported BSM particle and registers each supported converted vertex with the diagram generator. The process factory can therefore resolve the requested final states, construct the permitted tree topologies from the UFO interaction content and pass the resulting subprocesses to \texttt{MadGraphAmplitude}.

% How is the process choice presented to the user?
The converter can determine the names of the imported particles, but it cannot infer the intended hard process, perturbative truncation or resonance treatment from the UFO definition alone. The generated input therefore lists the available BSM particle names in a comment while leaving an explicit process skeleton for the user to complete. The QCD and electroweak orders are initialised to illustrative values and may be supplemented by model-specific restrictions through the new \texttt{CouplingOrders} interface, whose detailed operation is discussed in Section~\ref{sec:split-orders}. For each massive BSM particle, the converter also generates a commented command for setting its hard-process width to zero, while the standard on-shell-production snippets remain available but disabled. The model- and process-specific steering introduced by this development is therefore exposed as
\begin{lstlisting}[breaklines=true]
read <ModelName>.model

cd /Herwig/MatrixElements/Matchbox
set Factory:OrderInAlphaS 0
set Factory:OrderInAlphaEW 2

## You may use identifiers from the UFO particle list.
do Factory:Process p p -> [PARTICLE1_NAME] [PARTICLE2_NAME]

## One commented entry is generated for each BSM particle.
# cd /Herwig/<ModelName>
# set Particles/<particle name>:HardProcessWidth 0*GeV

read Matchbox/MadGraph-MadGraph.in
cd /Herwig/MatrixElements/Matchbox/Amplitudes
set MadGraph:Model <model absolute path>

# Set coupling orders, e.g.
# set MadGraph:CouplingOrders "NP^2<=2, NP==1"

## Generated only when a UFO value of alpha_s is available.
read LHC-<ModelName>-Couplings.in
\end{lstlisting}
The user replaces the particle placeholders, adjusts the coupling orders and activates only the width and on-shell prescriptions appropriate to the requested calculation. To this end, no process-dependent physics choice is made automatically by \texttt{ufo2herwig}.

% Parameter consistency, caching and scope.
The generated model writes \texttt{param\_card.dat} from its configured parameter values during initialisation and before each run, while \texttt{mg2herwig} obtains the parameter card required for amplitude generation from the standard \texttt{write\_param\_card} module of the same UFO package. When a real parameter named \texttt{aS} is present, its value is also used to initialise a model-specific LO running coupling at the UFO-defined $M_Z \,\mathrm{GeV}$, which is bound after the shower configuration so that the hard process and shower share the UFO input. If no such parameter is available in the UFO, the standard \texttt{Matchbox} coupling configuration is retained. Changes to the UFO inputs require regeneration of the converted model and steering files. After reading the input file, the compiled amplitude library is retained in the \texttt{Matchbox} build cache and reused when its \texttt{BornAmplitudes.dat} and \texttt{VirtAmplitudes.dat} manifests contain the requested subprocesses, while the run-time parameter card may be updated without recompilation. The existing \texttt{HPConstructor} workflow and the original single-order \textsf{MadGraph} interface remain unchanged, and the \texttt{Matchbox} additions may be disabled. The scope remains limited by the underlying UFO conversion and by the use of tree-level amplitudes: unsupported spin, Lorentz or colour structures, as well as vertices of multiplicity five or greater, are unavailable to the diagram generator, while general NLO UFO amplitudes, subtraction and NLO+PS matching are not addressed.

\section{Coupling Orders and Split Orders}
\label{sec:split-orders}

In a UFO model, every coupling carries integer powers of the coupling orders declared by the model, like the standard \texttt{QCD} and \texttt{QED} orders and, where required, additional custom orders such as an \texttt{NP} order counting insertions of new physics interactions or higher-dimensional operators~\cite{Degrande:2011ua,Darme:2023jdn}. Every tree diagram therefore has a definite power of each order. These labels do not fix the numerical size of a contribution, but they allow an automated ME generator to separate contributions with identical external states by their coupling structure. For BSM and EFT studies, this separation is often what is needed. If the amplitude is written schematically as $\mathcal{M}=\mathcal{M}_{\mathrm{SM}}+\mathcal{M}_{\mathrm{NP}}$, one might want the interference $2\operatorname{Re}(\mathcal{M}_{\mathrm{SM}}^{\ast}\mathcal{M}_{\mathrm{NP}})$ and the quadratic term $|\mathcal{M}_{\mathrm{NP}}|^2$ separately, not only their sum. \textsf{MadGraph} provides two kinds of restriction for this purpose~\cite{Alwall:2014hca}. Amplitude-level restrictions, such as \texttt{NP<=1}, \texttt{NP==1} or \texttt{NP>0}, limit the diagrams that are generated. Squared-order restrictions, such as $\texttt{NP}^2\texttt{==}k$, $\texttt{NP}^2\texttt{<=}k$ or $\texttt{NP}^2\texttt{>}k$, act on the products of amplitudes that make up $|\mathcal{M}|^2$, and so select individual quadratic and interference terms. Restricting only the QCD and electroweak orders, as the original interface did, therefore cannot isolate these contributions.

Model-specific restrictions are supplied through the string-valued \texttt{CouplingOrders} interface of \texttt{MadGraphAmplitude}, for example 
\begin{lstlisting}[breaklines=true] 
cd /Herwig/MatrixElements/Matchbox/Amplitudes 
set MadGraph:CouplingOrders "NP^2==2" 
\end{lstlisting} 
\texttt{MadGraphAmplitude} passes this string to \texttt{mg2herwig}, together with the QCD and electroweak orders set in the process factory. \texttt{mg2herwig} accepts comma- or whitespace-separated restrictions, normalises the separators and appends the restrictions unchanged to every \texttt{generate} and \texttt{add process} line built from \texttt{BornAmplitudes.dat} and, if required, from \texttt{VirtAmplitudes.dat}, after the usual \texttt{QCD<=}$n$ and \texttt{QED<=}$m$ bounds. Neither the order names nor the comparison operators are interpreted on the \textsf{Herwig} side. Any order declared by the imported UFO model can therefore be used, with any restriction syntax that \textsf{MadGraph} accepts, and \textsf{MadGraph} itself rejects orders that the model does not define. If \texttt{CouplingOrders} is empty, the generated process definitions and the behaviour of the interface are those of the original single-order implementation.

To apply a squared-order restriction, the amplitude must first be split by coupling order. Following \textsf{MadGraph}, the \emph{split orders} of a process are the coupling orders that carry a squared-order restriction, either directly or through an amplitude-level \texttt{==} or \texttt{>} restriction, which \textsf{MadGraph} converts into one. The diagrams of each subprocess are grouped by their powers of these orders, so that the amplitude decomposes as 
\begin{equation}
\mathcal{M}=\sum_{m=1}^{N_{\mathrm{A}}}\mathcal{M}_m ,
\label{eq:so-decomposition} 
\end{equation}
where $m$ labels the $N_{\mathrm{A}}$ distinct combinations $\mathbf{o}_m$ of split-order powers present in the subprocess. Each product $\mathcal{M}_m^{\ast}\mathcal{M}_n$ in $|\mathcal{M}|^2$ then carries the squared order $\mathbf{o}_m+\mathbf{o}_n$. For each subprocess, \textsf{MadGraph} checks every pair $(m,n)$ against the requested restriction $\Omega$ and records the outcome in a binary grid $\chi_{mn}$. An entry is one if $\mathbf{o}_m+\mathbf{o}_n$ satisfies $\Omega$ and zero otherwise. The grid is symmetric, and it depends only on the coupling orders, not on the phase-space point. It determines which products enter the requested squared ME, 
\begin{equation}
|\mathcal{M}|^2_{\Omega}=\sum_{m,n=1}^{N_{\mathrm{A}}}\chi_{mn}\,\mathcal{M}_m^{\ast}\mathcal{M}_n   =\sum_{m}\chi_{mm}\,|\mathcal{M}_m|^2    +2\sum_{m<n}\chi_{mn}\operatorname{Re}\big(\mathcal{M}_m^{\ast}\mathcal{M}_n\big) ,
\label{eq:so-me2}
\end{equation}
where the sums over helicities and colour flows are implicit. As an illustrative example, consider an EFT truncated at a single operator insertion, with one unit of \texttt{NP} per insertion. The amplitude then has the two components $\mathcal{M}_0$ and $\mathcal{M}_1$. The restrictions $\texttt{NP}^2\texttt{==0}$, $\texttt{==1}$ and $\texttt{==2}$ correspond to the grids,
\begin{equation}
\chi=\begin{pmatrix}
1&0\\0&0\end{pmatrix},\qquad   \begin{pmatrix}0&1\\1&0\end{pmatrix},\qquad   \begin{pmatrix}0&0\\0&1\end{pmatrix},
\end{equation}
which select $|\mathcal{M}_0|^2$, $2\operatorname{Re}(\mathcal{M}_0^{\ast}\mathcal{M}_1)$ and $|\mathcal{M}_1|^2$, respectively. Which squared order selects which term depends on the conventions of the model. In the BSM gluon model of Section~\ref{sec:validation}, each BSM gluon--quark vertex carries $\texttt{NP}=1$, so BSM gluon exchange in $q\bar q\to q\bar q$ has $\texttt{NP}=2$. Its interference with QCD exchange is therefore selected by $\texttt{NP}^2\texttt{==2}$, which gives the same off-diagonal grid. A single restriction can also select several products. If components with $\texttt{NP}=0$, 1 and 2 are all present, $\texttt{NP}^2\texttt{==2}$ corresponds to
\begin{equation}
\chi=\begin{pmatrix}0&0&1\\0&1&0\\1&0&0\end{pmatrix},
\end{equation}
which selects $|\mathcal{M}_1|^2+2\operatorname{Re}(\mathcal{M}_0^{\ast}\mathcal{M}_2)$.

The original interface gave \texttt{Matchbox} only the complete amplitude $\mathcal{M}$, without its split-order components or the grid, so a squared-order restriction could not be applied. With the present extension, the \textsf{MadGraph} output for \texttt{Matchbox} provides, for each subprocess, on a per-helicity-per-colour-flow basis, the components $\mathcal{M}_m$ separately, together with $N_{\mathrm{A}}$ and the grid $\chi_{mn}$ so that \texttt{Matchbox} can build $|\mathcal{M}|^2_{\Omega}$.

\section{Leading-Order Validation}
\label{sec:validation}

The new \texttt{Matchbox} UFO interface is validated by comparing two simulations that share the same UFO model, parameter values and amplitude provider, but differ in how the hard process enters \textsf{Herwig}. In the direct workflow, the model is converted with \texttt{ufo2herwig} and the hard process is generated by \texttt{Matchbox} with tree-level amplitudes supplied by \textsf{MadGraph} through \texttt{MadGraphAmplitude}, as described in Sections~\ref{sec:implementation} and~\ref{sec:split-orders}. In the reference workflow, labelled LHE+\textsf{Herwig}, LO events for the same process are generated with standalone \textsf{MadGraph} version~3.5.7~\cite{Alwall:2014hca}, and passed to \textsf{Herwig} through a Les Houches event file~\cite{Boos:2001cv,Alwall:2006yp}. Since both workflows evaluate the same \textsf{MadGraph} amplitudes, the comparison tests the components introduced in this work, namely the registration of the converted model with the diagram generator, the subprocess construction, the propagation of the UFO location and parameters, and the handling of coupling-order restrictions.

% Z+jet
\begin{figure}[htbp]
    \centering
    \includegraphics[width=0.49\textwidth]{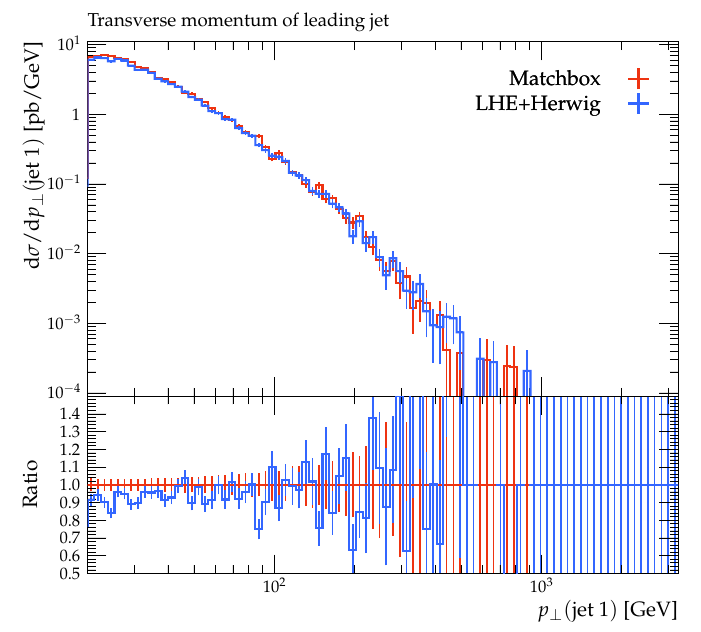}
    \includegraphics[width=0.49\textwidth]{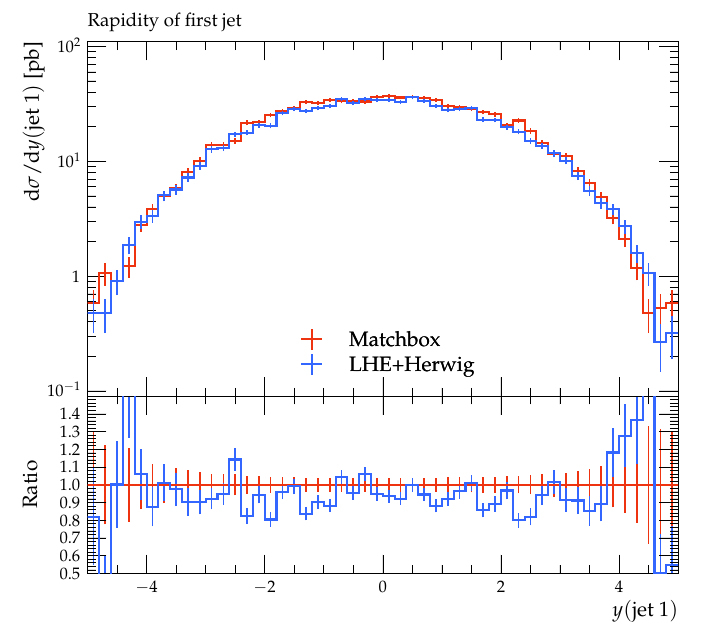}
    \includegraphics[width=0.49\textwidth]{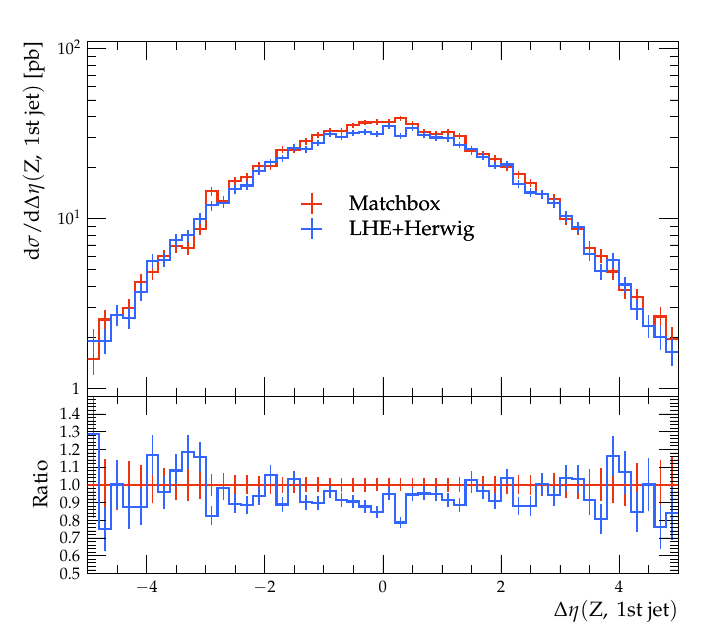}
    \includegraphics[width=0.49\textwidth]{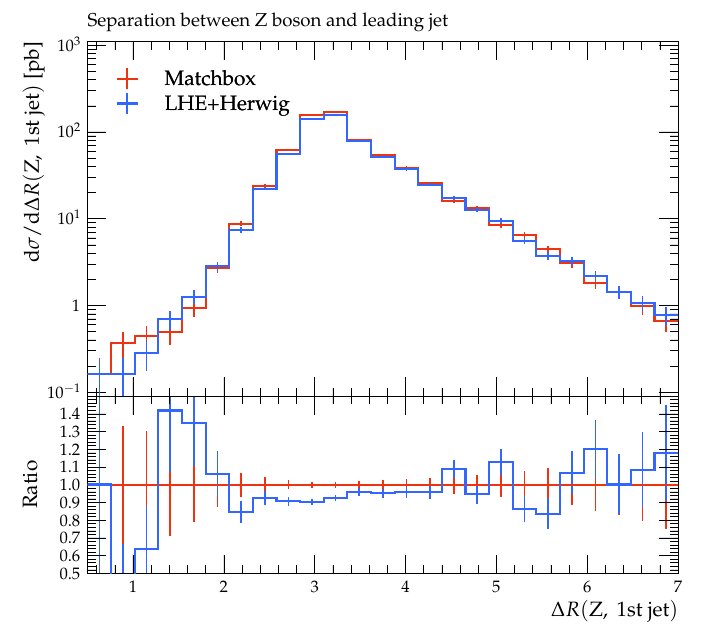}
    \caption{Comparison of the direct \texttt{Matchbox} and LHE+\textsf{Herwig} workflows for \(Z+\)jet production. Shown are the transverse momentum (upper left) and rapidity (upper right) of the leading jet, together with the pseudorapidity (lower left) and angular (lower right) separations between the \(Z\) boson and leading jet.}
    \label{fig:validation-zj}
\end{figure}

For a general phenomenological validation of the new \texttt{Matchbox} implementation, we consider the LO hard processes $pp\to Zj$ and $pp\to jj$, followed by the same parton-shower and hadronization configuration in the two workflows. The new split-orders implementation is validated in $q\bar q\to q\bar q$ with the introduction of a flavour-violating vector colour-octet Kaluza-Klein gluon (KK-gluon) to the SM Lagrangian~\cite{Randall:1999ee,Agashe:2006hk}. To show the correct propagation of spin-correlation information in the new implementation, we consider $pp\to t\bar t$ in the dilepton channel. All samples use LO hard MEs and are showered with \textsf{Herwig~7.3.0}~\cite{Bewick:2023tfi}, using the \texttt{CT14lo} PDF set~\cite{Dulat:2015mca} through LHAPDF~\cite{Buckley:2014ana} in the four-flavour scheme. In both workflows, the events are evolved with the default AO parton shower~\cite{Gieseke:2003rz,Bellm:2015jjp} and hadronized with the cluster model~\cite{Webber:1983if}, while multiple-parton interactions are switched off. Except for top-quark pair production, the renormalisation and factorisation scales are fixed to $\mu_{\mathrm{R}}=\mu_{\mathrm{F}}=m_Z=91.178\,\mathrm{GeV}$. The only generation cuts are $p_{\mathrm{T}}>20\,\mathrm{GeV}$ and $|y|<5$ on the final-state jets of the hard process. The $Z$ boson and the top quarks are produced on-shell and decayed by \textsf{Herwig}. The events are analysed with \textsf{Rivet}~4.0.1~\cite{Bierlich:2019rhm,Bierlich:2024vqo}. Production of new colour-singlet states is illustrated separately by the charged-Higgs pair-production example in Section~\ref{sec:examples}.

\begin{table}[htbp]
\centering
\begin{tabular}{lcccc}
\hline
Process &
$\sigma_{\texttt{Matchbox}}$ [pb] &
$\sigma_{\mathrm{LHE}}$ [pb] &
$\Delta$ [\%] &
$Z$ \\
\hline
$pp\to Zj$ &
$1.060 \times 10^4 \pm 30$ &
$1.062 \times 10^4 \pm 0.5$ &
$-0.17$ &
$0.59$ \\

$pp\to jj$, QCD &
$4.300 \times 10^8 \pm 1 \times 10^6$ &
$4.312 \times 10^8 \pm 2 \times 10^4$ &
$-0.28$ &
$1.22$ \\

$pp\to jj$, QED &
$1.179 \times 10^5 \pm 352$ &
$1.181 \times 10^5 \pm 6$ &
$-0.13$ &
$0.42$ \\

$q\bar q\to q\bar q$, $\texttt{NP}^2\texttt{==2}$ &
$4.273 \times 10^3 \pm 15$ &
$4.228 \times 10^3 \pm 9$ &
$1.06$ &
$2.57$ \\
\hline
\end{tabular}
\caption{Integrated LO hard-process cross-sections obtained with the direct \texttt{Matchbox} and LHE reference workflows. The model parameters, subprocess definitions, coupling-order restrictions, PDFs, scales and generation cuts are identical in the two calculations. The quoted uncertainties are Monte Carlo integration uncertainties. The relative difference is $\Delta=100\left(\sigma_{\texttt{Matchbox}}/\sigma_{\mathrm{LHE}}-1\right)$, and the discrepancy in units of the combined uncertainty is $Z=|\sigma_{\texttt{Matchbox}}-\sigma_{\mathrm{LHE}}|/\sqrt{\delta\sigma_{\texttt{Matchbox}}^2+\delta\sigma_{\mathrm{LHE}}^2}$, treating the two integration uncertainties as independent.}
\label{tab:validation-cross-sections}
\end{table}

For identical hard-process inputs, numerical agreement is assessed against the combined Monte Carlo integration uncertainty, and persistent statistically resolved deviations require investigation.

\begin{figure}[htbp]
    \centering
    \includegraphics[width=0.49\textwidth]{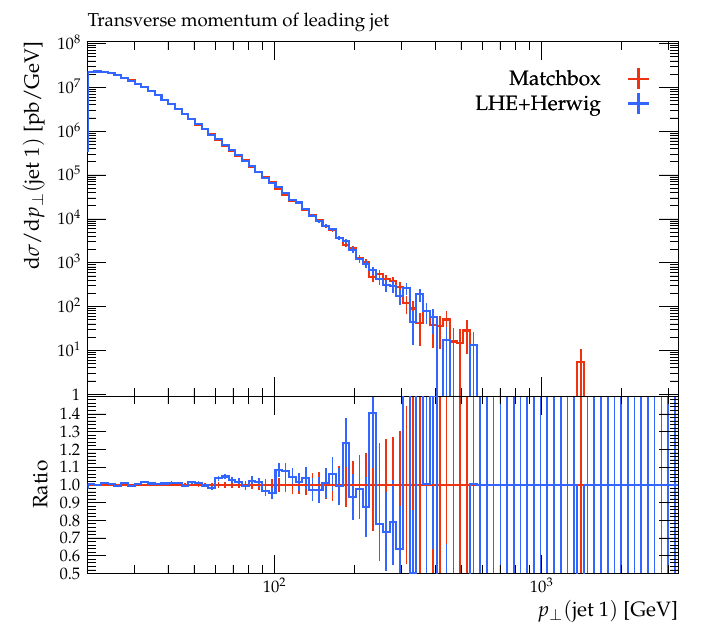}
    \includegraphics[width=0.49\textwidth]{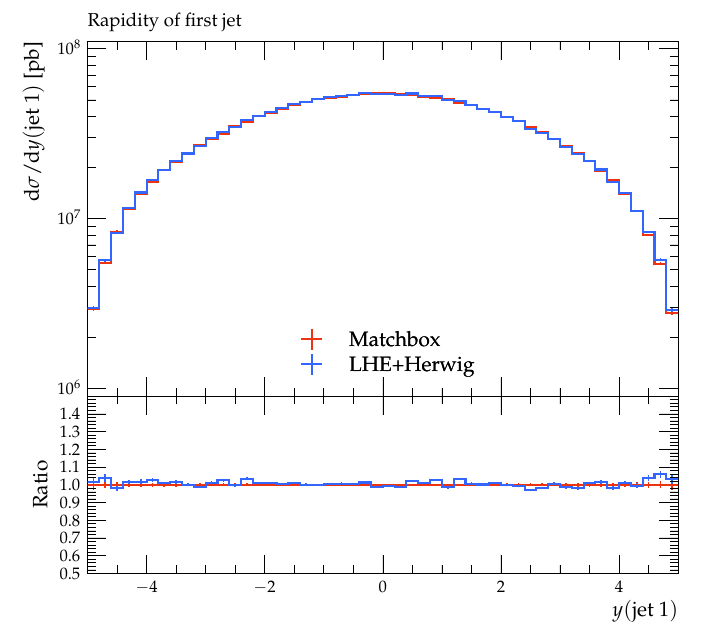}
    \includegraphics[width=0.49\textwidth]{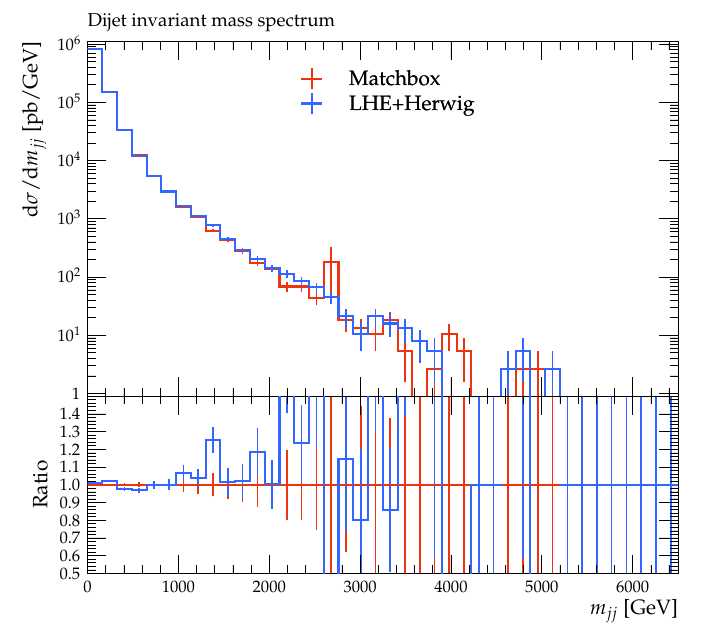}
    \includegraphics[width=0.49\textwidth]{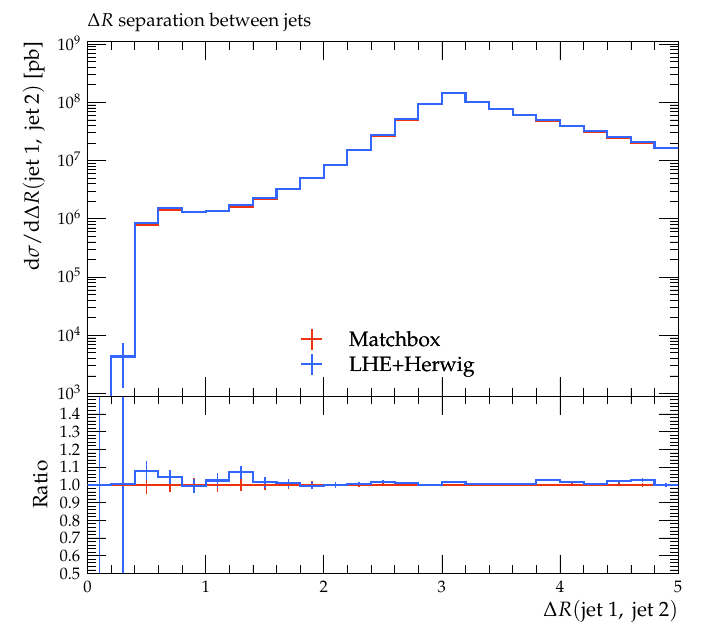}
    \caption{Comparison of the direct \texttt{Matchbox} and LHE+\textsf{Herwig} workflows for QCD-induced dijet production. Shown are the transverse momentum (upper left) and rapidity (upper right) of the leading jet, the dijet invariant mass (lower left) and the angular separation between the two leading jets (lower right).}
    \label{fig:validation-jj-qcd}
\end{figure}

\begin{figure}[htbp]
    \centering
    \includegraphics[width=0.49\textwidth]{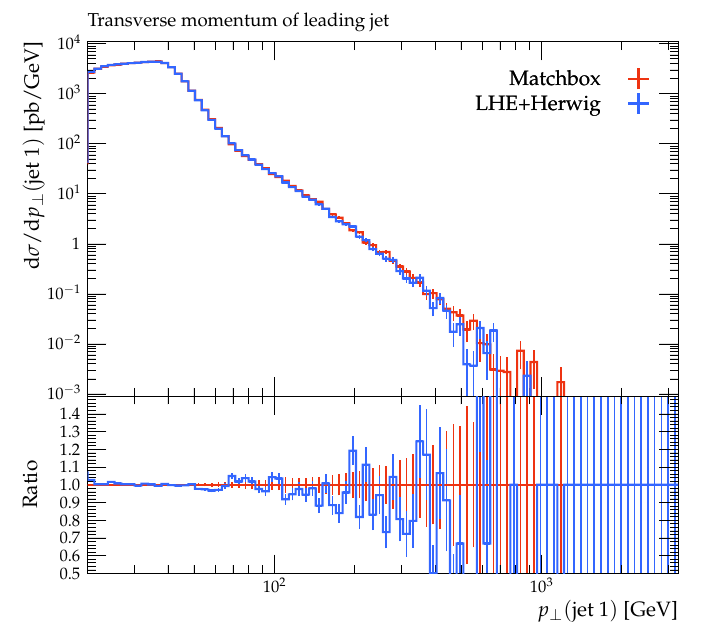}
    \includegraphics[width=0.49\textwidth]{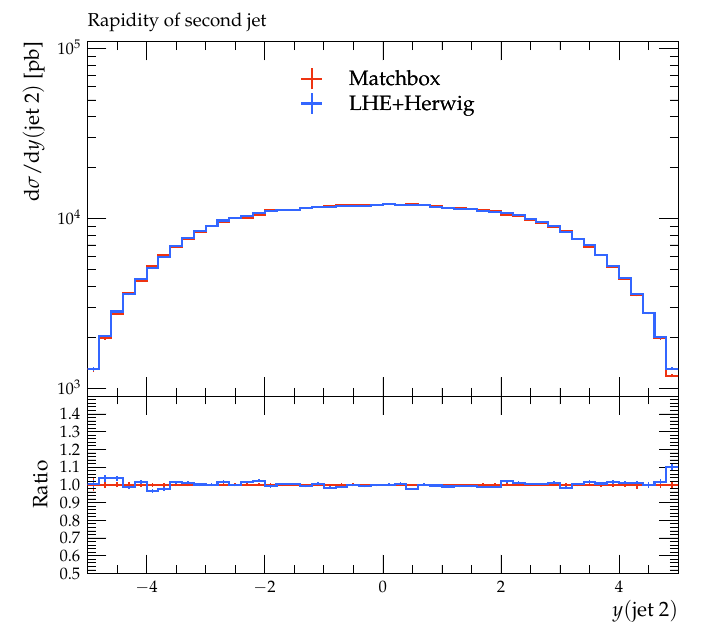}
    \includegraphics[width=0.49\textwidth]{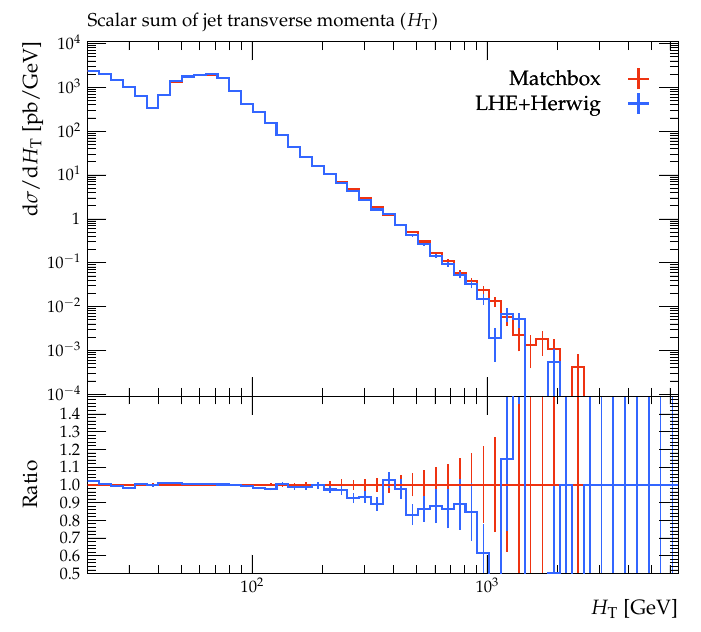}
    \includegraphics[width=0.49\textwidth]{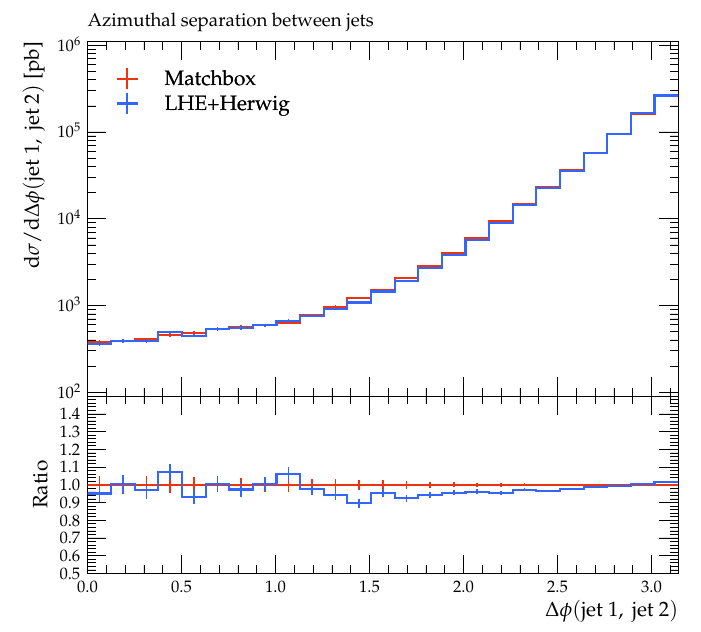}
    \caption{Comparison of the direct \texttt{Matchbox} and LHE+\textsf{Herwig} workflows for QED-induced dijet production. Shown are the transverse momentum of the leading jet (upper left), the rapidity of the subleading jet (upper right), the scalar sum of the jet transverse momenta $H_{\mathrm{T}}$ (lower left) and the azimuthal separation between the two leading jets (lower right).}
    \label{fig:validation-jj-qed}
\end{figure}

The SM processes are simulated with the type-II 2HDM UFO of Section~\ref{sec:examples}~\cite{Christensen:2009jx, Degrande:2014vpa}, so that they are also generated from a converted UFO model. At $\sqrt{s}=13\,\mathrm{TeV}$, we consider $pp\to Zj$ at $\mathcal{O}(\alpha_{\mathrm{s}}\alpha)$, analysed with the \texttt{MC\_ZJETS} routine, and dijet production at $\mathcal{O}(\alpha_{\mathrm{s}}^2)$ and $\mathcal{O}(\alpha^2)$, referred to as QCD- and QED-induced, respectively, and analysed with \texttt{MC\_JETS}. These samples test the ordinary \texttt{QCD} and \texttt{QED} restrictions through separate contributions of known coupling order. The results are shown in Figures~\ref{fig:validation-zj}-\ref{fig:validation-jj-qed}. For $Z$+jet production, the distributions show similar shapes, with residual normalisation differences visible in the ratios. The integrated cross-sections in Table~\ref{tab:validation-cross-sections} differ by less than $0.3\%$ for all three SM samples. For QCD-induced dijets, the distributions generally agree within the statistical uncertainties. For QED-induced dijets, the transverse momentum of the leading jet, the rapidity of the subleading jet and the scalar sum $H_{\mathrm{T}}$ of the jet transverse momenta agree within the statistical uncertainties. The azimuthal separation $\Delta\phi_{12}$ of the two leading jets agrees within a few percent, including the region away from the back-to-back configuration, which is populated only through additional radiation since the two partons are back-to-back at LO.

The largest fluctuations in the jet transverse-momentum and dijet invariant-mass distributions occur in the sparsely populated high-energy tails, where the Monte Carlo uncertainties increase substantially. The two workflows use independent phase-space samplers and therefore populate these regions with different effective statistics, limiting the precision of the comparison there. Sampling differences alone do not explain any persistent offsets in well-populated bins.

% QCD dijet

% QED dijet

\begin{figure}[htbp]
    \centering
    \includegraphics[width=0.49\textwidth]{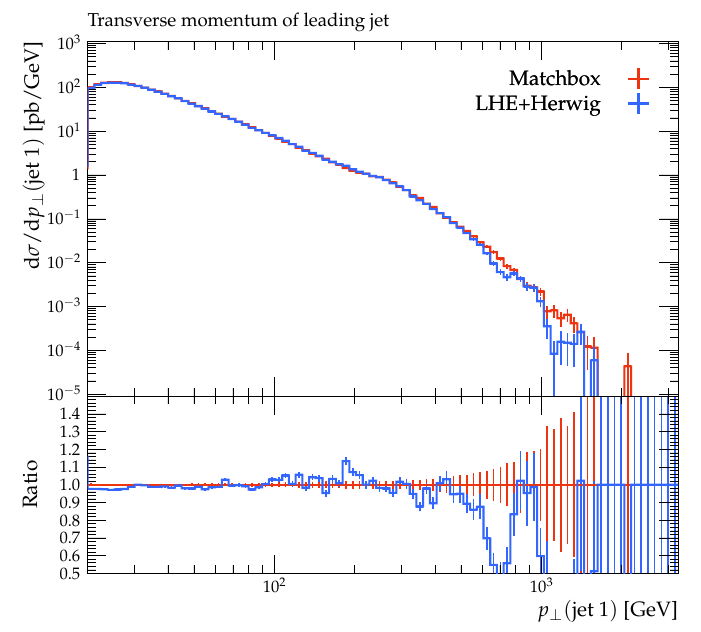}
    \includegraphics[width=0.49\textwidth]{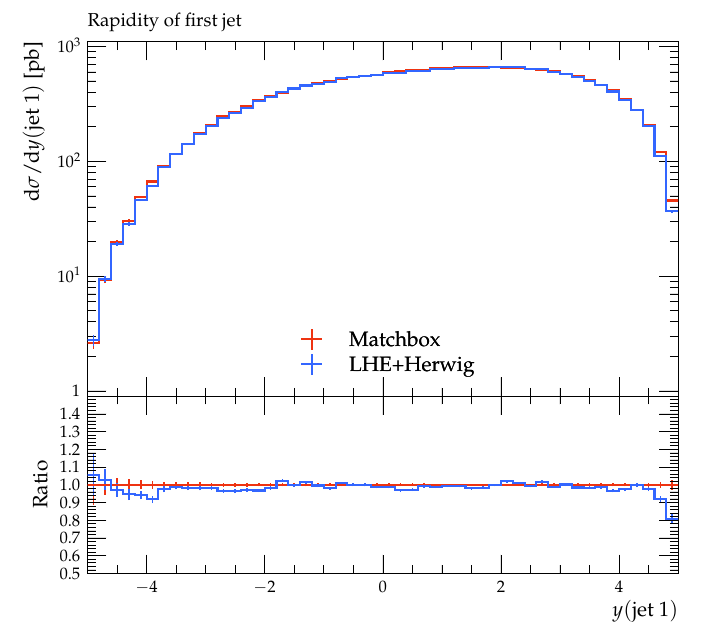}
    \includegraphics[width=0.49\textwidth]{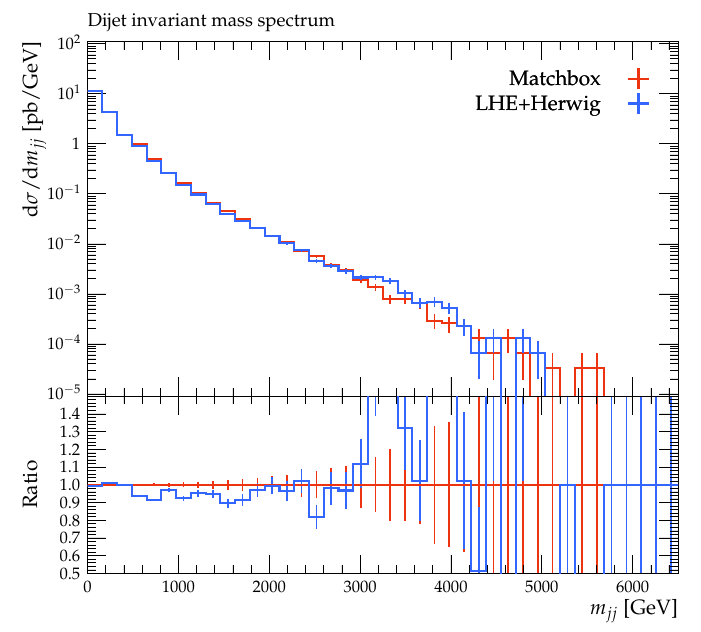}
    \includegraphics[width=0.49\textwidth]{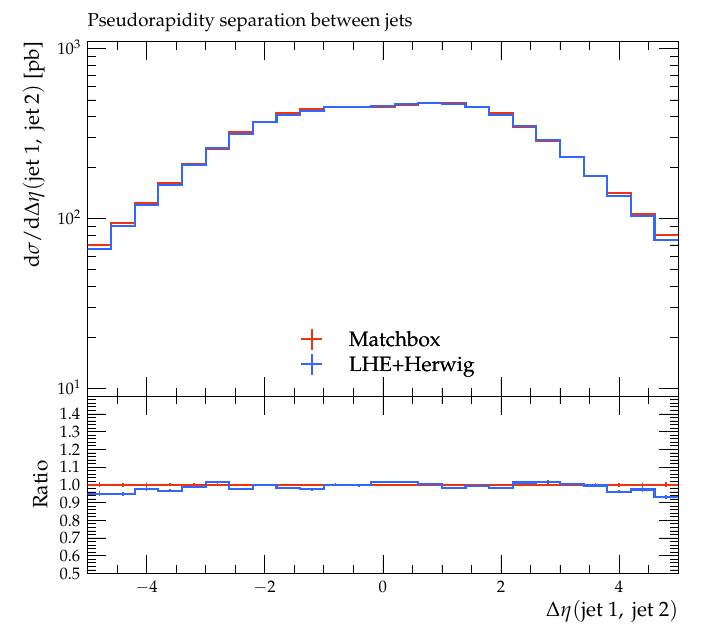}
    \caption{Comparison of the direct \texttt{Matchbox} and LHE+\textsf{Herwig} workflows for the \(\texttt{NP}^2\texttt{==2}\) interference contribution to \(q\bar q\to q\bar q\) in the KK-gluon model. Shown are the transverse momentum (upper left) and rapidity (upper right) of the leading jet, together with the dijet invariant mass (lower left) and pseudorapidity separation of the two leading jets (lower right). This comparison tests the propagation and evaluation of a model-specific squared coupling-order restriction through the automated interface.}
    \label{fig:validation-kkg-interference}
\end{figure}

The split-order infrastructure is validated with the KK-gluon model, \texttt{kkg\_FV\_UFO}~\cite{Drueke:2014pla}, using the UFO parameter values for the BSM gluon, $M_{\mathrm{KK}}=500\,\mathrm{GeV}$, $\Gamma_{\mathrm{KK}}=132\,\mathrm{GeV}$ and $\texttt{ctEta}=2.6$. In the original UFO, the KK-gluon-quark couplings only carry the order $\texttt{QCD}=1$, like the SM quark-gluon coupling. An additional order $\texttt{NP}=1$ is therefore assigned to these couplings, leaving their values unchanged. Dijet production at $\sqrt{s}=13\,\mathrm{TeV}$ is generated with the restriction $\texttt{NP}^2\texttt{==2}$, which selects the interference between KK-gluon and QCD-gluon exchange discussed in Section~\ref{sec:split-orders}. The SM and KK-exchange amplitudes carry $\texttt{NP}=0$ and 2, respectively, so their squared contributions are selected by $\texttt{NP}^2\texttt{==0}$ and $\texttt{NP}^2\texttt{==4}$. The interference restriction is applied through the \texttt{CouplingOrders} interface in the direct workflow and in the process definition of the reference sample. The integrated rates differ by $1.06\%$, corresponding to $2.57$ combined Monte Carlo standard deviations (Table~\ref{tab:validation-cross-sections}), while the distributions in Figure~\ref{fig:validation-kkg-interference} agree at the level of a few percent over most of the kinematic range.

% KK-gluon interference

Finally, we test the propagation of spin information from the hard process to the subsequent decays. As discussed in Section~\ref{sec:introduction}, the spin-density matrix of the hard process is available to the decays in the direct workflow, preserving the spin correlations of the produced particles~\cite{Richardson:2001df,Richardson:2018pvo}. We consider $pp\to t\bar t$ at $\sqrt{s}=8\,\mathrm{TeV}$ and $\mathcal{O}(\alpha_{\mathrm{s}}^2)$, generated with the 2HDM UFO and the dynamic scale \texttt{TopPairMassScale}, given by the invariant mass of the $t\bar t$ pair, with the top-quark decays restricted to dilepton final states. The predictions are compared with the CMS measurement of $t\bar t$ spin correlations in the dilepton channel~\cite{CMS:2016piu} through spin-sensitive observables, using the corresponding standard \textsf{Rivet} routine. In the LHE+\textsf{Herwig} workflow, the top quarks are written undecayed to the event file and decayed by \textsf{Herwig} without this information, so their decays are uncorrelated. A simulation was also considered in which spin correlations are switched off in a similar \texttt{Matchbox} run through \texttt{ShowerHandler:SpinCorrelations No}.

\begin{figure}[htbp]
    \centering
    \includegraphics[width=0.49\textwidth]{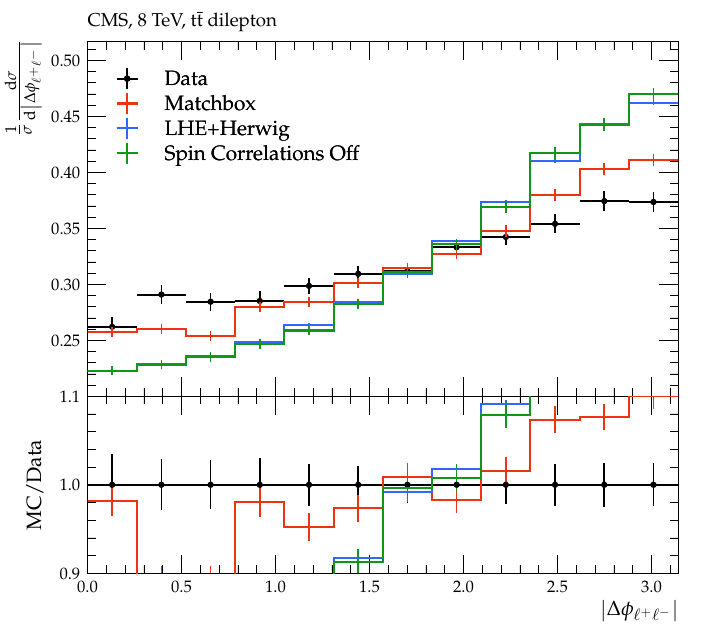}
    \includegraphics[width=0.49\textwidth]{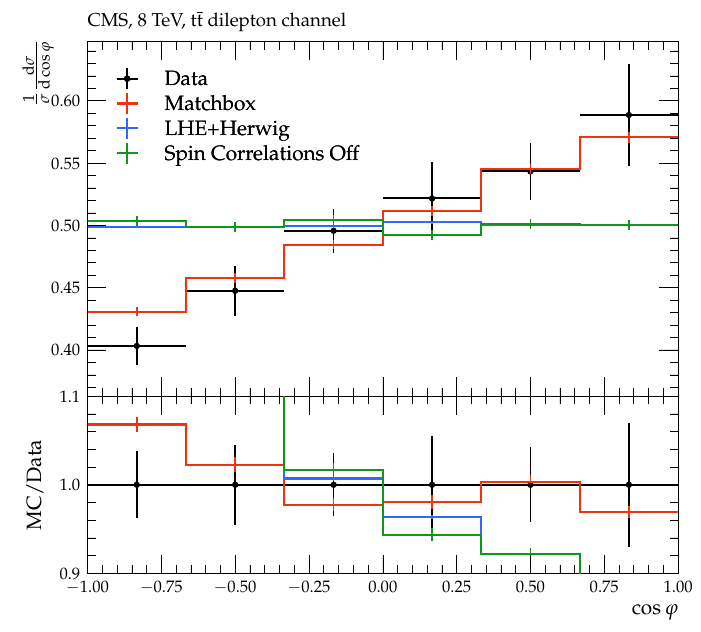}
    \includegraphics[width=0.49\textwidth]{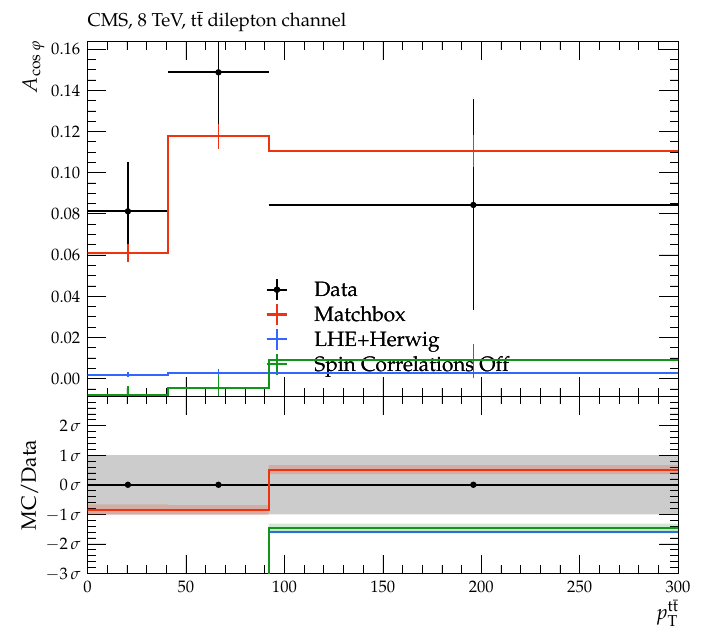}
    \caption{Leptonic observables in top-quark pair production at $\sqrt{s}=8\,\mathrm{TeV}$, compared with the CMS measurement~\cite{CMS:2016piu}. Shown are the azimuthal separation of the two leptons at particle level in the $e\mu$ channel (upper left), the cosine of the angle between the lepton directions in their parent top-quark rest frames (upper right) and the asymmetry $A_{\cos\varphi}$ as a function of the transverse momentum of the $t\bar t$ system (bottom), the latter two at parton level. The direct \texttt{Matchbox} prediction is shown with and without spin correlations, together with the LHE+\textsf{Herwig} prediction.}
    \label{fig:validation-ttbar-spin-correl}
\end{figure}

Figure~\ref{fig:validation-ttbar-spin-correl} shows the azimuthal separation $|\Delta\phi_{\ell^+\ell^-}|$ of the two leptons in the laboratory frame, together with the cosine of the angle $\varphi$ between the lepton directions in their parent top-quark rest frames and the asymmetry parameter $A_{\cos\varphi}\equiv\frac{N(\cos(\varphi)>0)-N(\cos(\varphi)<0)}{N_{\text{total}}}$ as a function of the transverse momentum of the $t\bar t$ system. The LHE+\textsf{Herwig} prediction coincides with the direct prediction without spin correlations, giving a flat $\cos\varphi$ distribution. With spin correlations enabled, the \texttt{Matchbox} prediction generally agrees with the data within experimental uncertainties for the spin-sensitive $\cos\varphi$ distributions. It also substantially improves the description of $|\Delta\phi_{\ell^+\ell^-}|$, although differences of up to about $10\%$ with respect to the data remain. These residual differences are likely to arise, at least in part, from the LO accuracy of the simulated samples. Top-quark pair production is known to receive sizeable NLO QCD corrections, which modify not only the overall normalisation but also the shapes of kinematic distributions, including the $t\bar t$ transverse-momentum distribution and the lepton angular observables considered here.

% ttbar spin correlations

These comparisons test the interface for the stated tree-level benchmarks and parameter points. They do not constitute a validation of arbitrary UFO models or their parameter space, and do not establish support for NLO UFO amplitudes, ultraviolet or rational $R_2$ counterterms, NLO subtraction or NLO+PS matching.

\section{Example Workflow and Reproducibility}
\label{sec:examples}

As a representative example, we consider the type-II two-Higgs-doublet model (2HDM) implementation of~\cite{Christensen:2009jx, Degrande:2014vpa}. The model extends the Standard Model scalar sector by a second weak doublet with the same hypercharge. Its physical scalar spectrum contains three neutral mass eigenstates, denoted $h_1$, $h_2$ and $h_3$ in the UFO model, together with a charged pair $h^+$ and $h^-$. The type-II Yukawa structure assigns the couplings of up-type quarks and those of down-type quarks and charged leptons to different scalar doublets. The supplied UFO additionally contains the ultraviolet and rational counterterms required for NLO QCD calculations, although only its tree-level content is used here.

The model is converted and compiled using
\begin{lstlisting}[breaklines=true]
ufo2herwig 2HDMtypeII --enable-bsm-shower --allow-fcnc
make -j8
\end{lstlisting}
where \texttt{-{}-enable-bsm-shower} includes the generalised BSM splitting functions in the shower build and \texttt{-{}-allow-fcnc} permits flavour-changing shower splittings. In this example, \texttt{ufo2herwig} converts 271 UFO vertices and produces the \texttt{FRModel} \texttt{C++} implementation, the dynamically loadable library \texttt{FRModel.so}, the repository configuration \texttt{FRModel.model} and the \texttt{LHC-Matchbox-FRModel.in} steering file.

The essential entries in the generated steering file are
\begin{lstlisting}[breaklines=true]
read snippets/Matchbox.in
read snippets/PPCollider.in

cd /Herwig/EventHandlers
set EventHandler:LuminosityFunction:Energy 13000*GeV

read Matchbox/StandardModelLike.in
read Matchbox/NonDiagonalCKM.in
read FRModel.model

cd /Herwig/MatrixElements/Matchbox
set Factory:OrderInAlphaS 0
set Factory:OrderInAlphaEW 2
do Factory:Process p p -> h+ h-

set /Herwig/FRModel/Particles/h+:HardProcessWidth 0*GeV
set /Herwig/FRModel/Particles/h-:HardProcessWidth 0*GeV

read Matchbox/MadGraph-MadGraph.in
cd /Herwig/MatrixElements/Matchbox/Amplitudes
set MadGraph:Model /path/to/2HDMtypeII

cd /Herwig/MatrixElements/Matchbox
set Factory:ScaleChoice Scales/SHatScale
read Matchbox/LO-DefaultShower.in
read LHC-FRModel-Couplings.in
read Matchbox/FiveFlavourScheme.in
read Matchbox/CT14.in

do /Herwig/MatrixElements/Matchbox/Factory:ProductionMode
cd /Herwig/Generators
saverun LHC-Matchbox-FRModel EventGenerator
\end{lstlisting}
This configures proton-proton collisions at $13\,\mathrm{TeV}$, selects charged-Higgs pair production at \(\mathcal{O}(\alpha_{\mathrm{s}}^0\alpha_{\mathrm{EW}}^2)\), treats the charged Higgs bosons as on-shell external particles and supplies the absolute UFO path to \texttt{MadGraphAmplitude}. The example uses the partonic centre-of-mass energy as the central scale, the default LO angular-ordered shower, the model-specific strong-coupling configuration and the five-flavour \texttt{CT14lo} PDF set. For a model defining an additional order \texttt{NP}, a squared-order contribution can instead be selected by adding
\begin{lstlisting}[breaklines=true]
set MadGraph:CouplingOrders "NP^2==2"
\end{lstlisting}
to the \texttt{MadGraphAmplitude} configuration, as discussed in Section~\ref{sec:split-orders}.

The integration and event generation are then performed through
\begin{lstlisting}[breaklines=true]
Herwig read LHC-Matchbox-FRModel.in
Herwig run LHC-Matchbox-FRModel.run -N 10000
\end{lstlisting}
The first command constructs and integrates the contributing subprocesses, generates and compiles the external \textsf{MadGraph} amplitudes and writes the run file. The second loads this configuration and generates the requested number of showered and hadronised events.

Reading the input causes \texttt{Matchbox} to identify ten ordered quark-antiquark subprocesses contributing to charged-Higgs pair production. \texttt{mg2herwig} translates these subprocesses and the requested coupling orders into the following \texttt{proc.dat}, where the machine-dependent model path has been abbreviated:
\begin{lstlisting}[breaklines=true]
set fortran_compiler gfortran --no_save
import model /path/to/2HDMtypeII
generate    1 -1 > -37 37 QCD<=0 QED<=2 @1
add process -1 1 > -37 37 QCD<=0 QED<=2 @2
add process -2 2 > -37 37 QCD<=0 QED<=2 @3
add process 2 -2 > -37 37 QCD<=0 QED<=2 @4
add process 4 -4 > -37 37 QCD<=0 QED<=2 @5
add process -4 4 > -37 37 QCD<=0 QED<=2 @6
add process -3 3 > -37 37 QCD<=0 QED<=2 @7
add process 3 -3 > -37 37 QCD<=0 QED<=2 @8
add process 5 -5 > -37 37 QCD<=0 QED<=2 @9
add process -5 5 > -37 37 QCD<=0 QED<=2 @10
output matchbox MG5 -f
\end{lstlisting}
The Particle Data Group identifiers $\pm37$ denote the charged Higgs bosons. The separate orderings of each quark-antiquark pair correspond to the two ordered incoming proton beams, while \texttt{@1}-\texttt{@10} are the process identifiers used by the compiled interface. The restrictions \texttt{QCD<=0} and \texttt{QED<=2} are inherited from the coupling orders specified in \texttt{LHC-Matchbox-FRModel.in}, and the final command selects the Matchbox-specific \textsf{MadGraph} output format. Numerical model parameters are supplied independently through \texttt{param\_card.dat} and may therefore be changed without recompiling the amplitude library. If the process, imported model or coupling-order restrictions are changed, the cached amplitude directory must be removed before repeating \texttt{Herwig read}. Modifications to the UFO definition additionally require rerunning \texttt{ufo2herwig} and recompiling the converted model.

Before using a newly converted UFO model for phenomenological production, at least one total LO cross section should be compared with a standalone \textsf{MadGraph} calculation using identical model parameters, subprocess definitions, coupling-order restrictions, PDFs, scales and phase-space cuts. The implementation, benchmark UFO models, input files and validation data used in this work are available at \cite{FeynRules:2HDM}.

\section{Conclusions}
\label{sec:conclusions}

We have presented an extension of the \texttt{ufo2herwig} conversion framework and the \texttt{Matchbox}-\textsf{MadGraph} interface that automates the use of BSM UFO models for LO hard-process generation in \textsf{Herwig~7}. The implementation connects the converted particles and vertices to the \texttt{Matchbox} process-construction infrastructure and automates external amplitude generation and parameter handling through model-specific steering. The new \texttt{CouplingOrders} interface forwards model-specific coupling-order restrictions to \textsf{MadGraph}, and the extended amplitude representation retains the individual split-order components together with their selection grid. Squared-order contributions, including interference terms, are therefore assembled consistently at the squared-ME level within \texttt{Matchbox}.

The implementation was validated against LO samples generated with standalone \textsf{MadGraph} from the same UFO models and passed to \textsf{Herwig} through LHE files. For $Z$+jet and QCD- and QED-induced dijet production generated from a converted 2HDM UFO, the integrated cross-sections agree to better than $0.3\%$. The showered distributions generally show similar shapes, with residual normalisation differences in the $Z$+jet comparison. The split-order comparison selects the $\texttt{NP}^2\texttt{==2}$ interference between KK-gluon and QCD-gluon exchange in $q\bar q\to q\bar q$. The integrated rates differ by $1.06\%$, corresponding to $2.57$ combined Monte Carlo standard deviations, while the distributions agree within a few percent over most of the kinematic range. This residual discrepancy remains to be understood.

In top-quark pair production, the spin-density matrix of the hard process is propagated to the top-quark decays. The direct workflow generally describes the spin-sensitive $\cos\varphi$ observables measured by CMS within experimental uncertainties and substantially improves the description of the dilepton azimuthal separation, although deviations of up to about $10\%$ remain. The undecayed LHE reference used here does not retain these production spin correlations and agrees with the direct prediction when spin correlations are switched off. These comparisons demonstrate the benefit of retaining the helicity amplitudes within \textsf{Herwig}, while the remaining differences from data must be interpreted within the LO accuracy of the calculation.

The present implementation is restricted to tree-level MEs and the LO shower configuration; general NLO UFO support and NLO+PS matching remain outside its scope. Useful next steps include broader support for UFO models with more involved colour and Lorentz structures and improved diagnostics or handling for unsupported vertices and inconsistent coupling-order requests. In the longer term, the same infrastructure provides a basis for extending the workflow to NLO-capable UFO models, combining \textsf{MadGraph} virtual amplitudes with the \texttt{Matchbox} subtraction and matching algorithms.

% Acknowledgements
\section*{Acknowledgements}
\noindent We thank our fellow \textsf{Herwig~7} authors for useful discussions. K.K. acknowledges support through an MCnet short-term studentship scheme through the LHC Physics Centre at CERN (LPCC) and The University of Manchester Faculty of Science and Engineering doctoral scholarship. MRM is supported by the UK Science and Technology Facilities Council (grant numbers ST/T001011/1 and ST/X000745/1). SP acknowledges support from the Deutsche Forschungsgemeinschaft (DFG, German Research Foundation) under Germany’s Excellence Strategy -- EXC3107–Project-ID533766364.

% --------------------------------------
% References 
\bibliography{bib}

\end{document}